# Representation and tuning controls for quantum kernels in political veracity classification

**Takahiro Tsuchiya**
Kyoto University of Foreign Studies, Kyoto, Japan
* Corresponding author: t_tsuchiya@kufs.ac.jp

## Abstract

Quantum classifiers for political text should be evaluated against classical models that account for input representation and model selection. We estimate the predictive gain of simulated quantum kernels on 981 PolitiFact news titles and 22,926 LIAR2 statements after duplicate and label-conflict removal. Full-dimensional and matched-input models are compared across three training sample sizes per dataset and ten random seeds, with model selection based on validation data and uncertainty estimated from paired test predictions. Mean quantum-minus-classical macro-F1 differences range from −0.0309 to +0.0008; all six multiplicity-adjusted intervals include zero. On LIAR2, adjusted upper bounds on quantum gain remain below 0.015 under both observation-based and speaker-based resampling. At the largest PolitiFact training size, quantum macro-F1 is 0.8206 versus 0.8200 for the initial matched classical kernel and 0.8569 for the full-dimensional classical model. Alternative classical tuning changes the matched-input difference from +0.0006 to +0.0157, although the direct tuning-change interval includes zero. These findings quantify the predictive contribution of quantum kernels and demonstrate why comparisons should include both full-dimensional and matched classical references with explicit tuning conditions.

## Introduction

Political fact-checking datasets provide a reproducible basis for evaluating methods for classifying contested information [1, 2]. These benchmarks measure prediction of assigned veracity labels rather than independent verification of claims. Quantum classifiers have been proposed for this domain, including PegasosQSVM [3]. The central question is how much predictive value a quantum component adds to a comparable classical procedure.

Quantum kernel methods encode inputs into states and use their similarities in a support vector machine (SVM) [4, 5, 6]. Generalization depends on the relation between representation, kernel geometry, and labels [7]. Broad benchmarks document strong classical performance and the influence of experimental design [8, 9]. Bandwidth calibration is an established issue [10], and numerical work links useful fidelity-kernel regimes to classical approximability [11]. Recent research on quantum support vector machines (QSVMs) for AI-generated text attribution also compares full representations and matched principal component analysis (PCA) inputs [12].

These studies motivate a specific empirical question for political veracity classification. Comparing a full-dimensional classical model with a compressed quantum model combines differences in input representation and kernel. Matching the input arrays addresses the representation difference, but identical numerical hyperparameter grids can imply different effective bandwidths after scaling. Model selection also matters because the procedure that wins on validation data need not have the highest test score. Comparing these conditions within the same experiment helps identify the sources of observed performance differences.

This study estimates the predictive gain of simulated quantum kernels on two political-text benchmarks and examines how input representation and classical tuning affect the comparison. We evaluate validation-selected models at three training sample sizes per dataset, using shared test sets and paired effect estimates. A supplementary sensitivity analysis varies classical kernel bandwidth calibration and the regularization search range while holding each quantum-selected representation fixed. The study extends established benchmarking principles to political veracity classification by quantifying predictive gains, their uncertainty, and the contribution of representation and tuning conditions to observed performance differences.

# Materials and methods

## Data sources and duplicate control

The PolitiFact analysis uses the fake and real CSV files in FakeNewsNet [13]. Only the title field is used. The frozen source contains 1,056 records, with fake coded 0 and real coded 1. LIAR2 is obtained from the public chengxuphd/liar2 release associated with Xu and Kechadi [14]; it extends the statement-classification resource introduced by Wang [15]. LIAR2 contains 22,962 records across its official training, validation, and test splits. Its six labels are treated as nominal classes for this analysis.

For duplicate detection, text is Unicode-normalized, case-folded, and whitespace-normalized. Text groups with conflicting labels are removed entirely. For consistent duplicates, one record is retained, giving precedence to the official test split, then validation, then training. This prevents the same normalized statement from appearing in two partitions. The encoder receives text with whitespace normalization while preserving case before its own tokenization. PolitiFact loses 71 duplicate rows and four conflicting rows, leaving 981 observations. LIAR2 loses 32 duplicate rows and four conflicting rows, leaving 22,926. S1 File records the source revisions, checksums, and cleaning rules; retained and excluded records and their reasons are reconstructed locally from the fixed source files rather than redistributed as source identifiers.

PolitiFact is assigned once to stratified training, validation, and test partitions using seed 1729. LIAR2 retains its cleaned official partitions. Table 1 summarizes the data used. The partitions are not separated by speaker or time. This secondary analysis uses public benchmark text and labels without participant recruitment or interaction. Speaker identifiers are used only to assess statistical dependence; speaker-history counts are excluded because their availability at the time of each target statement could not be verified. The author determined that formal ethics review was not required. Linking predictions to public source records could identify the speaker; the supplement therefore does not redistribute speaker information, record identifiers, source text or reference labels.

**Table 1 Data partitions and fitting-sample budgets**

| Dataset | Retained | Training pool | Validation | Test | Fitting budgets |
| --- | --- | --- | --- | --- | --- |
| PolitiFact | 981 | 588 | 196 | 197 | 100, 200, 400 |
| LIAR2 | 22926 | 18336 | 2295 | 2295 | 150, 300, 600 |

The fitting budgets are subsets of the training pool. They do not include the separately labeled validation set. PolitiFact sampling preserves the training-pool class proportions; LIAR2 fitting subsets contain equal numbers from each class. Validation and test distributions are not rebalanced.

## Analysis design

Preliminary evaluations of the LIAR2 test partition informed the study design. In the reported experiments, all model and hyperparameter selection used validation data only. The supplementary classical kernel tuning analysis was exploratory.

## Fitting samples and frozen text representation

For each dataset and training sample size, we generate ten stratified training subsets with seeds 0 through 9. Within a seed, larger subsets extend the class-specific samples used at smaller sizes. PolitiFact uses 100, 200, and 400 training observations; LIAR2 uses 150, 300, and 600, corresponding to 25, 50, and 100 observations per class. The validation and test sets remain fixed. The design estimates variation across training subsets conditional on the source pool and validation set. Model selection uses a separate labeled validation set of 196 PolitiFact and 2,295 LIAR2 observations; the stated sample sizes refer to classifier fitting, not total annotation requirements.

We use the final-layer [CLS] vector from the frozen Bidirectional Encoder Representations from Transformers (BERT) model bert-base-uncased, giving 768 features per text [16]. Tokenization uses a maximum length of 64 and batch size 32. The encoder runs in evaluation mode with float32 inference, deterministic algorithms and TensorFloat-32 (TF32) disabled; it is not fine-tuned. S1 File records the fixed model and tokenizer revision. Only one PolitiFact title and 85 LIAR2 statements exceed the 64-token limit, and no identical truncated token sequence occurs across partitions. Embeddings depend only on the fixed encoder and text.

## Classical and matched-input models

Classical models are implemented with scikit-learn [17]. The candidate families are a linear SVM on term frequency–inverse document frequency (TF–IDF) word unigrams and bigrams, linear and radial basis function (RBF) SVMs on full BERT embeddings, and linear and RBF SVMs on compressed BERT embeddings. TF–IDF vocabulary and weights are fitted on the training subset only, with sublinear term frequency, minimum document frequency one, and at most 20,000 features. Full BERT features are standardized using training-subset means and variances.

For compressed models, PCA is fitted only on the fitting subset using full singular-value decomposition. We examine 4, 8, and 12 components. A fitting-subset MinMaxScaler maps each retained component to $[0, \pi]$, after which all components are multiplied by an encoding scale of 0.1, 0.5, or 1.0. The fitted transformations are then applied to validation and test observations; extrapolated values are not clipped. Classical linear and RBF models receive exactly the same transformed arrays as the quantum model for each width and scale. This provides a representation control that the full-dimensional baselines alone cannot supply.

## Quantum feature map and model selection

The quantum model uses a fully connected ZZ feature map with one or two repetitions. Each repetition applies Hadamard gates, single-qubit phase gates $P(2x_i)$, and pairwise $CX–P(2(\pi-x_i)(\pi-x_j))–CX$ operations. The fidelity kernel is

$$K(x, x') = |\langle\varphi(x)|\varphi(x')\rangle|^2$$

and a classical SVM is fitted to the resulting kernel matrix. The circuit has no optimized variational parameters. Statevectors are evaluated in complex128 and fidelities in float64. The study evaluates predictive performance by noiseless classical simulation; quantum hardware and finite-shot estimation are outside its experimental design.

In the primary analysis, all SVM families use class-balanced weights and regularization parameter $C$ in $\{0.1, 1, 10\}$. RBF models additionally use $\gamma = g/p$, with $g$ in $\{0.1, 1, 10\}$ and $p$ the feature dimension. The quantum grid has 54 candidates per training subset: three widths, three scales, two repetition counts, and three $C$ values. The classical pool has 123 candidates across five families. Within each family, the first enumerated exact maximum resolves a validation tie. Across classical families, ties follow the fixed order TF–IDF, full linear, full RBF, matched linear, then matched RBF.

Validation macro-F1 selects one quantum candidate and one candidate from the entire classical pool for each seed and training sample size. The selections and full validation search are saved before test prediction. The primary comparison evaluates these two selection procedures. Separately, linear and RBF controls are tuned on the width and scale selected by each quantum winner to assess performance with matched inputs. The training-subset constant baseline predicts the lowest numeric label (0) when class counts tie, as in balanced LIAR2 subsets. A supplementary reference predicts the majority class of the full cleaned training pool (label 1); it uses additional class-frequency information and is not included in the primary validation selector.

## Outcomes and uncertainty

The primary outcome is macro-F1, the unweighted mean of class-specific F1 scores. Accuracy and per-class precision, recall, and F1 are secondary outcomes. For each of six dataset-by-training-size comparisons, we calculate the mean across ten seeds of the paired quantum-minus-classical macro-F1 differences. The ten seeds share a fixed test set.

We use a paired crossed bootstrap, motivated by methods for data arrays with crossed dependence [18, 19]. Each replicate resamples ten training-seed indices and the test-observation indices with replacement, applying the same sampled observations to both methods and all sampled seeds. Macro-F1 is recalculated per seed with a fixed class list before averaging. We report 10,000-replicate percentile 95% intervals and Bonferroni-adjusted intervals at a nominal marginal level of 99.1667% for the six primary comparisons. The intervals are approximate because macro-F1 is nonlinear and only ten fitting-subset seeds are available.

Inference is conditional on the training pool, validation set, and fitted models. Observation resampling assumes exchangeable test items. To assess dependence among LIAR2 statements by the same speaker, we resample whole speaker groups and training seeds. The initial analysis uses 2,000 draws for pointwise 95% intervals; the supplementary analysis uses 50,000 draws for 95% and Bonferroni-adjusted 99.1667% intervals, retaining the six-comparison adjustment for the three speaker-based contrasts. Missing speakers receive observation-specific groups. S1 File reconstructs speaker grouping and resampling order locally from fixed public sources. Predictions are indexed by corpus positions that remain linkable after source reconstruction.

An absolute macro-F1 gain of 0.02 is used as a study-specific descriptive reference for potentially useful predictive improvement, rather than a formal equivalence or deployment threshold.

## Exploratory tuning and paired comparison analyses

The initial matched RBF selected the upper $C$ boundary in 44 of 60 runs and the upper bandwidth-factor boundary in 46, while quantum selection favored input scale 0.1 in 47. For an RBF kernel, multiplying inputs by $s$ multiplies the effective exponent by $s^2$ at fixed $\gamma$. These observations motivated an exploratory sensitivity analysis of classical bandwidth calibration and regularization.

For each saved quantum winner, the sensitivity holds its training-fitted PCA and scaled arrays fixed and sets $\gamma = g/[d \, \mathrm{Var}(X_{train})]$, using the population variance of all entries in the transformed training array. Both $g$ and $C$ range over $\{10^{-3}, 10^{-2}, 10^{-1}, 1, 10, 10^2, 10^3\}$, giving 49 candidates per run. Validation macro-F1 selects the candidate before test prediction. This variance normalization makes the RBF kernel invariant to a common positive rescaling of the input array. The alternative grid changes both bandwidth calibration and regularization range and is not a strict superset of the initial grid.

We report 42 paired contrasts defined by seven comparisons across six dataset–training-size settings. They include quantum versus each matched RBF, matched RBF versus full-dimensional RBF, and the selected classical procedure versus full-dimensional RBF. Exploratory intervals use 10,000 paired crossed-bootstrap draws at pointwise 95% levels without multiplicity adjustment. The identity $Q - F = (Q - R) + (R - F)$, where $Q$ is quantum, $R$ the alternative matched RBF, and $F$ full RBF, decomposes mean paired scores. The second term combines PCA, scaling, and separate validation tuning.

## Implementation checks and reproducibility

Separate Qiskit circuits verified the optimized statevector implementation across 24 width, scale, and repetition configurations [20]. A clean-environment computational replay regenerated the primary embeddings, validation searches, predictions and statistical summaries with identical scientific results. S2 Text describes additional CPU and RBF sensitivity checks. S1 File provides source revisions, dependency locks, prediction outputs and executable analyses. Recalculation from saved predictions reproduced all primary and exploratory contrasts and speaker-group analyses.

# Results

## Primary comparisons on fixed test sets

Table 2 presents the six primary comparisons. Mean quantum macro-F1 ranges from 0.7855 to 0.8206 on PolitiFact and from 0.2167 to 0.2446 on LIAR2. The corresponding validation-selected classical means are 0.8044–0.8515 and 0.2211–0.2438. Quantum-minus-classical differences are negative for five comparisons and slightly positive for LIAR2 with 600 fitting examples, where the mean difference is 0.0008.

The LIAR2 balanced-subset constant predicts class 0, giving accuracy 0.1320 and macro-F1 0.0389. The full-training-pool majority predicts class 1, giving accuracy 0.2876 and macro-F1 0.0745. Its greater accuracy than the fitted models reflects the imbalanced six-class test distribution; the fitted models have higher macro-F1. These two constant references answer different information-budget questions and are both retained in S2 Text.

### Table 2 Primary macro F1 comparisons

| Dataset | n | Classical | Quantum | $\Delta$ | 95% interval | Adjusted interval |
| --- | --- | --- | --- | --- | --- | --- |
| PolitiFact | 100 | 0.8044 | 0.7855 | -0.0190 | [-0.0585, 0.0195] | [-0.0740, 0.0350] |
| PolitiFact | 200 | 0.8121 | 0.7988 | -0.0133 | [-0.0432, 0.0141] | [-0.0582, 0.0231] |
| PolitiFact | 400 | 0.8515 | 0.8206 | -0.0309 | [-0.0656, 0.0035] | [-0.0780, 0.0171] |
| LIAR2 | 150 | 0.2211 | 0.2167 | -0.0045 | [-0.0163, 0.0073] | [-0.0208, 0.0112] |
| LIAR2 | 300 | 0.2331 | 0.2221 | -0.0109 | [-0.0218, 0.0001] | [-0.0261, 0.0040] |
| LIAR2 | 600 | 0.2438 | 0.2446 | +0.0008 | [-0.0092, 0.0109] | [-0.0128, 0.0149] |

Values are means over ten fitting-subset seeds. $\Delta$ is quantum minus validation-selected classical. Intervals use paired crossed resampling of seeds and fixed-test observations. The adjusted intervals have nominal marginal coverage 99.1667% for six comparisons; their familywise interpretation is approximate. Fitting budgets exclude additional validation labels.

All six adjusted intervals contain zero (Fig 1). The adjusted upper bounds on quantum improvement are 0.0350, 0.0231, and 0.0171 for PolitiFact training sizes 100, 200, and 400, and 0.0112, 0.0040, and 0.0149 for LIAR2 sizes 150, 300, and 600. All three LIAR2 upper bounds and the largest PolitiFact upper bound fall below the 0.02 reference. The smaller PolitiFact training samples have wider intervals, with 197 observations in the common test set.

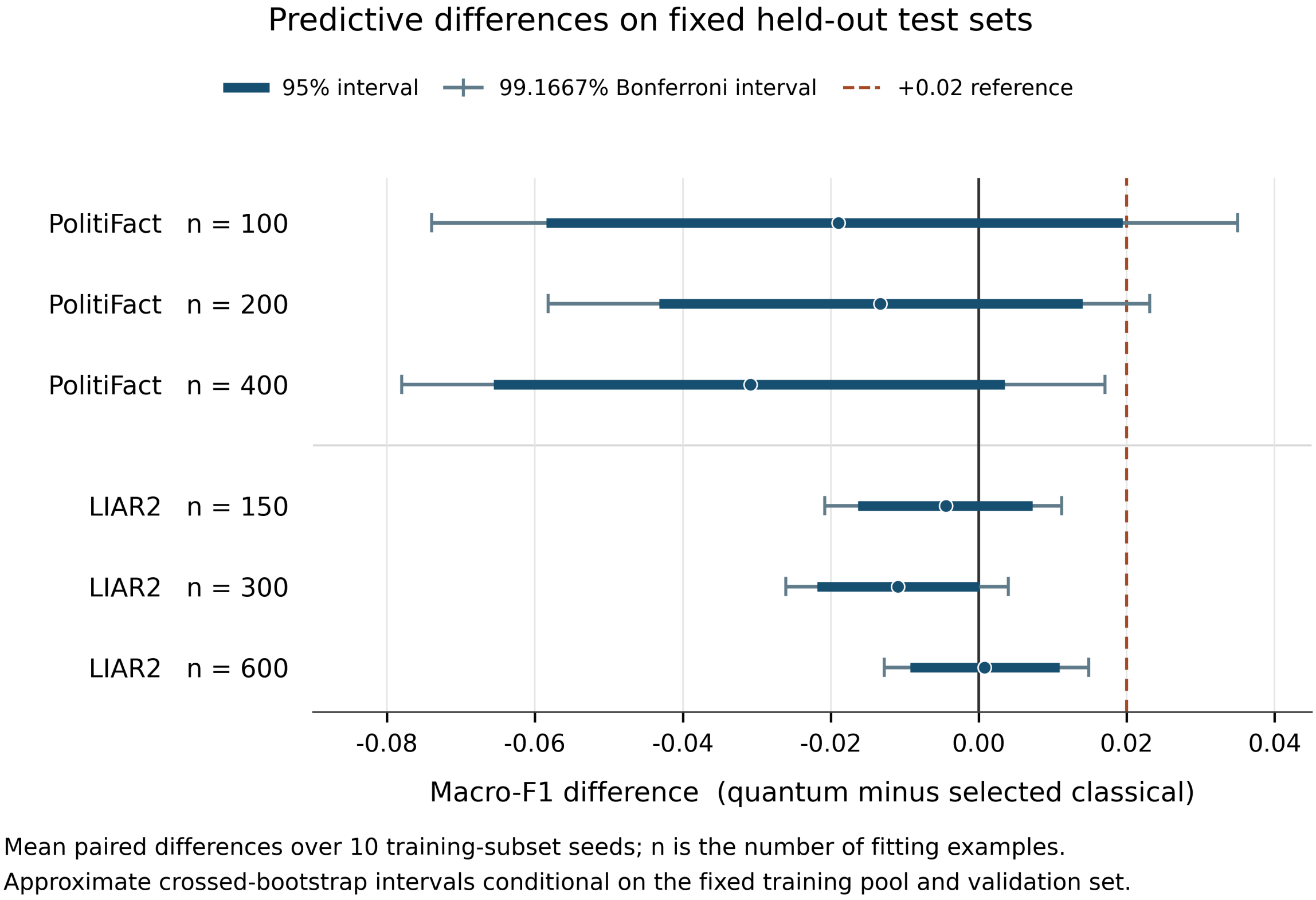

**Fig 1 Predictive differences on fixed held out test sets**

Points are mean paired macro-F1 differences over ten training-subset seeds. Thick intervals are approximate 95% paired crossed-bootstrap intervals; thin intervals are the 99.1667% Bonferroni-adjusted intervals for six comparisons. The vertical lines mark zero and the +0.02 reference.

## Representation and tuning comparisons

Fig 2 displays the primary model means. At the largest PolitiFact training size, quantum, initial matched RBF and full BERT RBF macro-F1 scores are 0.8206, 0.8200 and 0.8569. For LIAR2, the corresponding values are 0.2446, 0.2391 and 0.2470. Full RBF outperforms the validation-selected classical mean in all six settings; at PolitiFact $n = 200$, the selection difference is $-0.0211$ (selected classical minus full RBF).

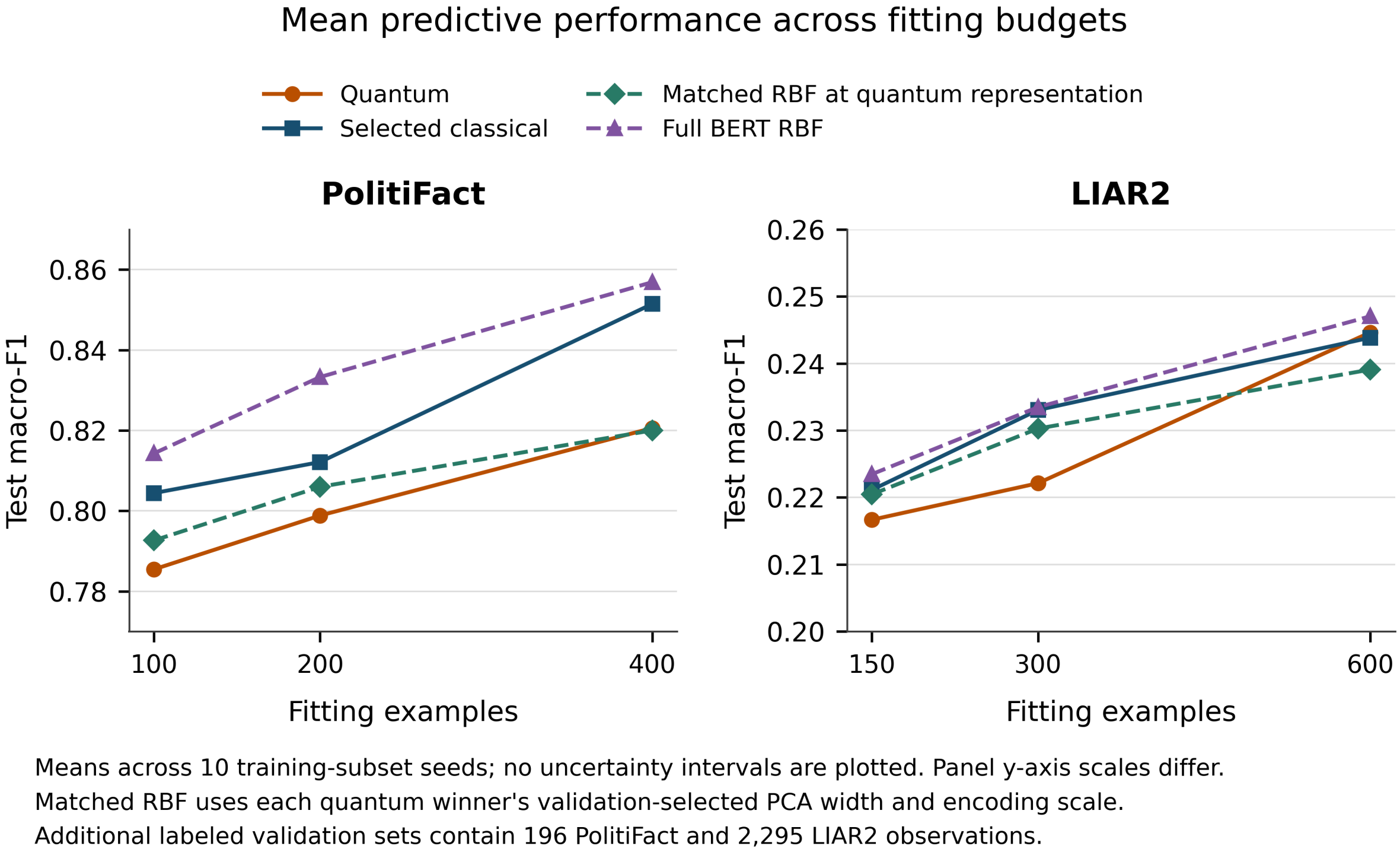

### Fig 2 Mean predictive performance by training sample size

Mean macro-F1 over ten training subsets; panel scales differ. Matched RBF uses each quantum winner’s PCA width and scale, with $C$ and $\gamma$ selected separately on validation data. Full BERT RBF uses 768 features. Validation sets contain 196 PolitiFact and 2,295 LIAR2 observations.

Alternative matched RBF means are 0.7906, 0.7973 and 0.8049 on PolitiFact and 0.2178, 0.2326 and 0.2416 on LIAR2. Relative to the initial matched RBF, the alternative improves some scores but not others. Quantum-minus-alternative differences range from −0.0104 to +0.0157. Table 3 reports the paired decomposition and selection contrasts; S1 File provides all 42 exploratory contrasts.

### Table 3 Exploratory paired comparisons with the alternative matched RBF

| Dataset | n | Q − R | R − F | C − F |
| --- | --- | --- | --- | --- |
| PolitiFact | 100 | -0.0051<br>[-0.0304, 0.0209] | -0.0237<br>[-0.0574, 0.0088] | -0.0099<br>[-0.0326, 0.0049] |
| PolitiFact | 200 | +0.0016<br>[-0.0233, 0.0267] | -0.0360<br>[-0.0704, -0.0025] | -0.0211<br>[-0.0492, -0.0008] |
| PolitiFact | 400 | +0.0157<br>[-0.0109, 0.0439] | -0.0520<br>[-0.0886, -0.0171] | -0.0054<br>[-0.0245, 0.0069] |
| LIAR2 | 150 | -0.0012<br>[-0.0106, 0.0088] | -0.0056<br>[-0.0161, 0.0049] | -0.0023<br>[-0.0108, 0.0052] |
| LIAR2 | 300 | -0.0104<br>[-0.0214, 0.0001] | -0.0009<br>[-0.0130, 0.0108] | -0.0004<br>[-0.0107, 0.0097] |
| LIAR2 | 600 | +0.0030<br>[-0.0056, 0.0114] | -0.0054<br>[-0.0154, 0.0043] | -0.0032<br>[-0.0097, 0.0009] |

Each entry gives a mean macro-F1 difference and its pointwise 95% paired crossed-bootstrap interval. R denotes the matched RBF with variance-normalized bandwidth; F denotes full BERT RBF; C denotes the validation-selected classical procedure. These exploratory intervals are not multiplicity-adjusted. $Q - F$ equals $(Q - R) + (R - F)$ for the point estimates; interval endpoints do not add.

At PolitiFact $n = 400$, the quantum-minus-full-RBF difference is −0.0363. With the initial matched RBF, it decomposes as $+0.0006 - 0.0369$; with the alternative RBF, it is $+0.0157 - 0.0520$. The full-pipeline result is unchanged while the matched-kernel comparison moves. The alternative matched-versus-full difference is −0.0520 [−0.0886, −0.0171]; the quantum-versus-alternative difference is +0.0157 [−0.0109, 0.0439]. The direct alternative-minus-initial-RBF difference at this training size is −0.0151 [−0.0435, 0.0114]. All six direct-change intervals include zero, indicating uncertainty in the estimated tuning effect.

Quantum selection chooses width 12 in 46 of 60 runs, scale 0.1 in 47, and one repetition in 56. Selected PCA representations retain 27.8%–55.7% of training-subset variance. The alternative RBF never selects the upper bandwidth boundary; C reaches its upper boundary in 14 runs and the bandwidth factor its lower boundary in nine. These frequencies characterize the sensitivity of the fitted models to the specified search ranges.

## Speaker sensitivity

The LIAR2 test observations form 978 speaker groups. The 50,000-draw speaker-by-seed analysis gives adjusted intervals of [−0.0206, 0.0124], [−0.0255, 0.0057], and [−0.0130, 0.0145] at training sizes 150, 300, and 600, respectively. All upper bounds fall below 0.015, consistent with the observation-based analysis. S2 Text reports the pointwise intervals and Monte Carlo diagnostics. Of 2,295 test observations, 1,958 (85.32%) have a speaker represented in the full training pool. Across seeds, the proportions sharing a speaker with the actual training subset are 38.34–42.48%, 46.58–49.06%, and 52.98–55.38% at the three training sizes.

# Discussion

The results quantify the predictive contribution of simulated quantum kernels to political veracity classification. On LIAR2, adjusted upper bounds on quantum gain are below 0.015 macro-F1 at all three training sample sizes under both observation-based and speaker-based resampling. PolitiFact yields upper bounds of 0.0171–0.0350. The estimates provide a quantitative basis for assessing the predictive benefit of a quantum component within the evaluated pipelines.

The matched comparisons show why input representation and classical tuning should be examined together. At PolitiFact $n = 400$, the quantum-minus-matched difference changes from +0.0006 to +0.0157 under the alternative classical grid, while the quantum-versus-full-RBF gap remains −0.0363. The arithmetic decomposition distinguishes matched-kernel score differences from differences between full and compressed pipelines, including their separate tuning. Reporting both full-dimensional and matched references, together with effective bandwidth ranges, makes these comparisons interpretable.

These findings extend established quantum machine learning benchmarking results [8, 9] and matched-input text evaluations [12] to political veracity classification. Bandwidth is important in quantum and classical kernels [10], and the exploratory analysis here quantifies changes in the matched comparison when classical bandwidth calibration and regularization are varied together. Previous quantum fake-news classification [3] and numerical studies of classical approximability [11] address different datasets or mechanisms. The present study contributes task-specific estimates of predictive gain and evidence on the sensitivity of comparisons to representation and tuning.

Model selection also affects the comparison. The full RBF family has a higher test mean than the broader classical selector in all six settings, including a difference of 0.0211 on PolitiFact with 200 training examples. Expanding the candidate set or changing its grid can alter validation selection without improving test performance. Evaluations should report individual model-family results alongside the broader validation-selected procedure.

For computational social science, the results identify priorities for political-text classification. On LIAR2, the fitted models outperform the full-training-pool majority reference in macro-F1 despite lower accuracy, underscoring the importance of evaluating performance across all six veracity classes. Preserving informative representations and evaluating well-tuned classical models should precede the introduction of quantum components. The low absolute macro-F1 scores also motivate evaluation of richer contextual and evidential representations alongside text-only inputs.

The estimates characterize the evaluated BERT representations, ZZ feature maps of up to 12 qubits, and observed data partitions. Speaker overlap, prior evaluation of the LIAR2 test partition, and possible semantic near-duplicates or encoder pretraining exposure [21] motivate prospective evaluations on speaker-disjoint, temporally separated or independent corpora. The exploratory tuning comparison varies bandwidth and regularization jointly; a factorial comparison could distinguish their effects.

## Conclusions

This study quantifies the predictive gain of simulated quantum kernels in political veracity classification under controlled representation and model selection conditions. Across two datasets and six training budgets, mean quantum-minus-classical differences range from −0.0309 to +0.0008. On LIAR2, adjusted upper bounds on quantum gain remain below 0.015 macro-F1 under both observation-based and speaker-based resampling. The matched comparisons and paired decompositions show how input representation and tuning conditions affect the interpretation of kernel performance differences. Future evaluations of quantum classifiers for political text should therefore report full-dimensional and matched classical references and their tuning conditions.

## Data and code availability

S1 File provides author-generated predictions indexed by positions in the ordered cleaned corpus, numerical results, analysis code, configurations, checksums, and reconstruction instructions. Source data are publicly accessible from FakeNewsNet and chengxuphd/liar2 at the fixed revisions listed in S1 File. Readers obtain five source CSVs and associated documentation directly from the upstream providers under their terms; the reader verifies checksums and reconstructs cleaning, partitions, labels, record order, and speaker grouping locally. Third-party text, source IDs, per-record reference labels, speaker information, and correspondence tables are not redistributed. Statistical replay runs without model weights or new training and can run offline from a complete verified cache. Full computational reconstruction additionally requires the pinned encoder and model fitting. Original code within the author’s licensing authority is licensed under MIT; original predictions, aggregates, and explanations within that authority are licensed under CC BY 4.0. Third-party and institution-owned material outside that authority is excluded.

### Funding

This work was supported by the Ministry of Education, Culture, Sports, Science and Technology (MEXT), Japan, through the Supporting Pioneering Research through AI for 1,000 Discovery challenges (SPReAD) program (grant number JPMXP1726267148 awarded to TT; https://www.mext.go.jp/aifors_spread/). The funder had no role in study design, data collection and analysis, decision to publish, or preparation of the manuscript.

### Competing interests

The author declares no competing interests.

## Acknowledgments

OpenAI Codex assisted with computational workflow design, analysis code, plotting code and figure preparation, reference checking and manuscript drafting. ChatGPT assisted with manuscript revision. Outputs were checked against source references, Qiskit calculations, numerical tests, saved predictions and computational reruns.

# Supporting information

S1 is a separate archive. For access inquiries, contact the corresponding author.

S1 File. Analysis code, predictions, and numerical results. Includes primary and sensitivity analyses, fixed source manifests, verification records, and instructions for reconstructing evaluation information and reproducing the statistics.

S2 Text. Extended methods and results. Search grids, model-level summaries, sensitivity analyses, and computational verification.

S3 Text. Japanese abstract.

# S2 Text Extended methods and model specific results

## Analysis design

The primary analysis includes six dataset-by-training-size contrasts and ten training-subset seeds per contrast. The primary statistic is the mean seedwise macro-F1 difference, rather than macro-F1 calculated from pooled predictions. The separate validation labels are outside the stated training sample sizes. S1 File records the analysis configuration.

The RBF sensitivity analysis was exploratory. The full-training-pool majority reference, grid-boundary summaries, and adjusted speaker intervals are supplementary diagnostics based on the retained data and predictions.

## Search grid

| Family | Inputs | Candidates per subset |
| --- | --- | --- |
| TF–IDF linear SVM | Training-fitted word 1–2 grams; $C = 0.1, 1, 10$ | 3 |
| Full BERT linear SVM | 768 standardized features; three $C$ values | 3 |
| Full BERT RBF SVM | 768 standardized features; three $C$ and three $\gamma$ factors | 9 |
| Matched linear SVM | Three PCA widths × three scales × three $C$ values | 27 |
| Matched RBF SVM | Three widths × three scales × three $C$ × three $\gamma$ factors | 81 |
| Quantum kernel SVM | Three widths × three scales × two repetitions × three $C$ | 54 |

Widths are 4, 8, 12; encoding scales are 0.1, 0.5, 1.0; repetitions are 1, 2. RBF $\gamma$ is factor/$p$, where factor is 0.1, 1, or 10 and $p$ is the feature dimension. All learned transformations are fitted only on the training subset. The first enumerated candidate wins a validation-score tie. Across classical-family ties the priority is TF–IDF, full linear, full RBF, matched linear, matched RBF. The table lists the family-specific candidate counts.

## Labels and data exclusions

| Dataset | Integer label mapping |
| --- | --- |
| PolitiFact | 0 fake; 1 real |
| LIAR2 | 0 pants-fire; 1 false; 2 barely-true; 3 half-true; 4 mostly-true; 5 true |

From 1,056 PolitiFact rows, 71 duplicate rows and four conflicting rows were excluded. From 22,962 LIAR2 rows, 32 duplicate rows and four conflicting rows were excluded. Conflict groups were discarded, then consistent duplicates were resolved with test > validation > training precedence. S1 File supplies the source counts, immutable revisions, checksums, and cleaning rules. Excluded source identifiers are reconstructed locally from the fixed files rather than redistributed. Only exact normalized-text overlap is prevented; semantic near-duplicates may remain.

## All model summaries

Means and standard deviations (SDs) describe variation across ten training-subset seeds. The selected-classical row reports the validation-selected procedure. Matched models ("at Q" in the tables) use each selected quantum model’s width and scale. The balanced LIAR2 training-subset constant baseline resolves its tie to class 0. The additional population-frequency reference chooses class 1 from full cleaned-training counts [2419, 5276, 2879, 2966, 2735, 2061] for classes 0–5. It uses 18,336 training labels to identify the majority and is a descriptive reference outside the original selection procedure.

## PolitiFact

| Fitting n | Model | Mean macro F1 | Seed SD | Mean accuracy |
| --- | --- | --- | --- | --- |
| 100 | Full BERT linear | 0.8071 | 0.0216 | 0.8102 |
| 100 | Full BERT RBF | 0.8143 | 0.0270 | 0.8188 |
| 100 | Training majority | 0.3604 | 0.0000 | 0.5635 |
| 100 | Matched linear at Q | 0.7907 | 0.0202 | 0.7919 |
| 100 | Matched RBF at Q | 0.7926 | 0.0330 | 0.7949 |
| 100 | TF–IDF linear | 0.7390 | 0.0290 | 0.7457 |
| 100 | Selected classical | 0.8044 | 0.0335 | 0.8086 |
| 100 | Selected quantum | 0.7855 | 0.0316 | 0.7888 |
| 200 | Full BERT linear | 0.8328 | 0.0212 | 0.8355 |
| 200 | Full BERT RBF | 0.8333 | 0.0192 | 0.8360 |
| 200 | Training majority | 0.3604 | 0.0000 | 0.5635 |
| 200 | Matched linear at Q | 0.8017 | 0.0261 | 0.8025 |
| 200 | Matched RBF at Q | 0.8060 | 0.0243 | 0.8066 |
| 200 | TF–IDF linear | 0.7768 | 0.0228 | 0.7817 |
| 200 | Selected classical | 0.8121 | 0.0279 | 0.8147 |
| 200 | Selected quantum | 0.7988 | 0.0202 | 0.8015 |
| 400 | Full BERT linear | 0.8459 | 0.0293 | 0.8482 |
| 400 | Full BERT RBF | 0.8569 | 0.0143 | 0.8589 |
| 400 | Training majority | 0.3604 | 0.0000 | 0.5635 |
| 400 | Matched linear at Q | 0.8173 | 0.0229 | 0.8178 |
| 400 | Matched RBF at Q | 0.8200 | 0.0165 | 0.8208 |
| 400 | TF–IDF linear | 0.7905 | 0.0157 | 0.7944 |
| 400 | Selected classical | 0.8515 | 0.0243 | 0.8533 |
| 400 | Selected quantum | 0.8206 | 0.0317 | 0.8234 |

### LIAR2

| Fitting n | Model | Mean macro F1 | Seed SD | Mean accuracy |
|---|---|---|---|---|
| 150 | Full BERT linear | 0.2183 | 0.0088 | 0.2258 |
| 150 | Full BERT RBF | 0.2235 | 0.0093 | 0.2315 |
| 150 | Balanced-subset constant | 0.0389 | 0.0000 | 0.1320 |
| 150 | Matched linear at Q | 0.2182 | 0.0137 | 0.2350 |
| 150 | Matched RBF at Q | 0.2205 | 0.0124 | 0.2319 |
| 150 | TF–IDF linear | 0.2105 | 0.0086 | 0.2144 |
| 150 | Selected classical | 0.2211 | 0.0117 | 0.2303 |
| 150 | Selected quantum | 0.2167 | 0.0136 | 0.2282 |
| 150 | Training-pool majority | 0.0745 | 0.0000 | 0.2876 |
| 300 | Full BERT linear | 0.2203 | 0.0083 | 0.2278 |
| 300 | Full BERT RBF | 0.2335 | 0.0100 | 0.2427 |
| 300 | Balanced-subset constant | 0.0389 | 0.0000 | 0.1320 |
| 300 | Matched linear at Q | 0.2307 | 0.0132 | 0.2376 |
| 300 | Matched RBF at Q | 0.2303 | 0.0143 | 0.2387 |
| 300 | TF–IDF linear | 0.2258 | 0.0100 | 0.2293 |
| 300 | Selected classical | 0.2331 | 0.0145 | 0.2406 |
| 300 | Selected quantum | 0.2221 | 0.0126 | 0.2270 |
| 300 | Training-pool majority | 0.0745 | 0.0000 | 0.2876 |
| 600 | Full BERT linear | 0.2275 | 0.0121 | 0.2351 |
| 600 | Full BERT RBF | 0.2470 | 0.0148 | 0.2531 |
| 600 | Balanced-subset constant | 0.0389 | 0.0000 | 0.1320 |
| 600 | Matched linear at Q | 0.2375 | 0.0096 | 0.2444 |
| 600 | Matched RBF at Q | 0.2391 | 0.0112 | 0.2458 |
| 600 | TF–IDF linear | 0.2384 | 0.0097 | 0.2409 |
| 600 | Selected classical | 0.2438 | 0.0171 | 0.2517 |
| 600 | Selected quantum | 0.2446 | 0.0121 | 0.2498 |
| 600 | Training-pool majority | 0.0745 | 0.0000 | 0.2876 |

## Paired bootstrap and speaker sensitivity

For each bootstrap draw, seed indices and observation indices are sampled independently with replacement, keeping the model pair aligned. Test sampling is ordinary rather than class-stratified, so class totals may vary. Each seed’s macro-F1 is computed with the fixed class list and the paired differences are averaged over sampled seeds. Main intervals use 10,000 draws and seed 3307082293 for PolitiFact or 1510603743 for LIAR2; random draws are coupled across budgets within a dataset. Percentile endpoints are approximate. The Bonferroni marginal level is $1 - 0.05/6 = 0.9916667$.

| LIAR2 fitting n | Speaker groups | Pointwise 95% interval |
|---|---|---|
| 150 | 978 | [-0.0155, 0.0076] |
| 300 | 978 | [-0.0209, 0.0014] |
| 600 | 978 | [-0.0091, 0.0100] |

The speaker sensitivity resamples whole normalized speaker groups and fitting-subset seeds with 2,000 draws using seed 1510603744. All members of a sampled group receive its multiplicity; total sampled observation count can vary. Missing speakers receive unique observation-specific groups. These intervals are pointwise.

### Multiplicity-adjusted speaker-by-seed sensitivity

The supplementary analysis uses 50,000 draws with random seed 2026120201 and the same 978 test groups. Group and training-seed resampling follow the primary method. Two-sided percentile tails are $0.05/(2 \times 6)$, allocating approximately 208 draws per tail. The three intervals retain the adjustment used for the six primary comparisons. Five consecutive 10,000-draw blocks assess Monte Carlo stability.

Five consecutive 10,000-draw blocks gave adjusted upper endpoints ranging from 0.01159 to 0.01281 ($n = 150$), 0.00531 to 0.00622 ($n = 300$), and 0.01425 to 0.01465 ($n = 600$). This diagnostic describes Monte Carlo variation in the computed endpoints, not an additional confidence interval or new empirical sample. All block intervals include zero and all upper endpoints remain below 0.02.

The 540 saved prediction outputs contain predicted-label arrays and numerical positions in the reconstructed, ordered cleaned dataset. The reader reconstructs cleaned records, test ordering, reference labels and speaker grouping in a separate local directory from the pinned source files. Group ordering preserves the original resampling sequence. The archive does not redistribute source record IDs, per-record reference labels, speaker strings, group assignments or correspondence tables. Corpus positions remain linkable through source reconstruction.

| Fitting n | 95% interval | 99.1667% adjusted interval |
| --- | --- | --- |
| 150 | [-0.0163, 0.0078] | [-0.0206, 0.0124] |
| 300 | [-0.0215, 0.0012] | [-0.0255, 0.0057] |
| 600 | [-0.0092, 0.0108] | [-0.0130, 0.0145] |

## Representation and kernel diagnostics

Across 60 selected quantum configurations, width 12 appears 46 times, scale 0.1 appears 47 times, and one repetition appears 56 times. Full RBF is selected from the classical pool 33 times. These are descriptive frequencies within the finite validation grid. Selected PCA retained variance ranges from 27.8% to 55.7%. Full per-run diagnostics are supplied in S1 File.

For a training kernel $K$, off-diagonal statistics use its upper-triangular entries excluding the diagonal. Label alignment is the Frobenius inner product of centered $K$ and the centered matrix indicating equal labels, divided by their Frobenius norms. Effective rank is $\exp(-\Sigma\, p_i \log p_i)$, where $p_i$ are the nonnegative eigenvalues normalized to sum to one; tiny negative eigenvalues are set to zero for this diagnostic. These diagnostics characterize the selected finite kernels.

## Computational verification

A clean-environment computational replay used local copies of hash-verified raw data and pretrained model files. Data cleaning, all 23,907 embeddings, all 60 primary validation searches, all 480 prediction outputs, and statistical summaries were regenerated. Feature values, all 10,620 candidate-validation records, selected configurations, predictions, and statistical summary values agreed exactly with the primary execution; timing metadata and paths were excluded from comparison. S1 File provides the computational verification reports.

A separate CPU audit verified 60 run receipts, 480 prediction arrays, validation winners, training IDs, test labels, and source hashes. Six seed-zero reconstructions yielded 48 exact prediction-array matches, including the constant baseline and duplicate family outputs. Maximum selected-kernel error was $8.66 \times 10^{-15}$. Four original BERT batches had maximum CPU-to-GPU absolute embedding error $1.01 \times 10^{-5}$.

Statistical reproduction uses supplied predicted-label arrays and evaluation information reconstructed locally from fixed source CSV files and documentation. Once the complete source cache is verified, replay can run offline without model weights or fitting. Full computational reconstruction separately acquires the pinned text and pretrained weights, recreates embeddings, reruns validation searches and predictions, and regenerates statistics. S1 File provides source code, dependency locks, and reproduction instructions.

CPU-only replay after source reconstruction reproduced six primary 10,000-draw contrasts, three initial 2,000-draw speaker contrasts, all 42 exploratory 10,000-draw contrasts, and the additional 50,000-draw speaker intervals. Reconstructed arrays matched all 540 archived prediction outputs. Statistical replay uses saved predictions; full computational verification is described above.

## Exploratory bandwidth sensitivity

The exploratory analysis holds each of the 60 quantum-selected input arrays fixed. The alternative RBF uses $\gamma = g/[d\ \mathrm{Var}(X_train)]$, with population variance over all training-array entries. C and g each take 0.001, 0.01, 0.1, 1, 10, 100, 1000. Validation macro-F1 selects among 49 candidates per run before test prediction. The alternative changes the bandwidth definition as well as the search range.

| Dataset | n | Quantum | Initial matched RBF | Alternative matched RBF | Full RBF |
| --- | --- | --- | --- | --- | --- |
| PolitiFact | 100 | 0.7855 | 0.7926 | 0.7906 | 0.8143 |
| PolitiFact | 200 | 0.7988 | 0.8060 | 0.7973 | 0.8333 |
| PolitiFact | 400 | 0.8206 | 0.8200 | 0.8049 | 0.8569 |
| LIAR2 | 150 | 0.2167 | 0.2205 | 0.2178 | 0.2235 |
| LIAR2 | 300 | 0.2221 | 0.2303 | 0.2326 | 0.2335 |
| LIAR2 | 600 | 0.2446 | 0.2391 | 0.2416 | 0.2470 |

The initial matched RBF selects the C and bandwidth-factor upper boundaries in 44 and 46 runs. The alternative selects its C upper boundary in 14 runs and lower boundary in four, its bandwidth-factor lower boundary in nine, and upper boundary in none. Test means change in both directions. Full-dimensional RBF reaches the initial C upper boundary in 42 of 60 runs and the bandwidth-factor upper boundary in none.

### Grid-boundary selections by dataset and fitting budget

Each row contains ten validation-selected configurations. Initial and full grids use $C, g \in \{0.1, 1, 10\}$; the alternative uses $\{0.001, 0.01, 0.1, 1, 10, 100, 1000\}$. Initial $\gamma = g/p$ and alternative $\gamma = g/[d\ \mathrm{Var}(X_train)]$ differ in definition. Boundary counts describe the locations of selected hyperparameters within each grid.

| Dataset | n | RBF variant | C lower / upper | g lower / upper |
| --- | --- | --- | --- | --- |
| politifact | 100 | Initial matched | 0 / 10 | 0 / 7 |
| politifact | 100 | Alternative matched | 0 / 2 | 1 / 0 |
| politifact | 100 | Full BERT | 0 / 10 | 4 / 0 |
| politifact | 200 | Initial matched | 0 / 10 | 0 / 10 |
| politifact | 200 | Alternative matched | 0 / 3 | 1 / 0 |

| Dataset | n | RBF variant | C lower / upper | g lower / upper |
| --- | --- | --- | --- | --- |
| politifact | 200 | Full BERT | 0 / 9 | 5 / 0 |
| politifact | 400 | Initial matched | 0 / 9 | 0 / 10 |
| politifact | 400 | Alternative matched | 0 / 1 | 0 / 0 |
| politifact | 400 | Full BERT | 0 / 10 | 7 / 0 |
| liar2 | 150 | Initial matched | 6 / 4 | 3 / 5 |
| liar2 | 150 | Alternative matched | 2 / 1 | 1 / 0 |
| liar2 | 150 | Full BERT | 4 / 3 | 2 / 0 |
| liar2 | 300 | Initial matched | 2 / 6 | 1 / 5 |
| liar2 | 300 | Alternative matched | 1 / 2 | 2 / 0 |
| liar2 | 300 | Full BERT | 1 / 7 | 4 / 0 |
| liar2 | 600 | Initial matched | 2 / 5 | 1 / 9 |
| liar2 | 600 | Alternative matched | 1 / 5 | 4 / 0 |
| liar2 | 600 | Full BERT | 2 / 3 | 3 / 0 |

S1 File supplies all 42 exploratory paired contrasts. These use 10,000 paired crossed draws, seeds 2026110603 and 2026110604, and pointwise 95% intervals without multiplicity adjustment. The score decomposition is verified to floating-point precision. The representation-pipeline term includes scaling and separately tuned hyperparameters.

Replay of the sensitivity analysis in an isolated CPU environment reproduced all 2,940 candidate records and 60 selected configurations, excluding timing metadata, and all 60 original prediction files byte for byte. S1 File contains the corresponding execution records.

## Representation audit and numerical stability

One PolitiFact title and 85 LIAR2 statements exceed 64 tokens. No exact token-sequence collision occurs across splits after truncation. In LIAR2, 1,958 of 2,295 test observations have a speaker represented in the training pool. The test-row overlap with speakers in each actual training subset is 38.34–42.48% at $n = 150$, 46.58–49.06% at $n = 300$, and 52.98–55.38% at $n = 600$. Speaker resampling addresses dependence within the observed corpus.

An additional computation with 50,000 draws and a different fixed random seed checked Monte Carlo stability of the primary intervals. All six adjusted-interval zero-inclusion decisions and comparisons with the 0.02 reference were unchanged. The largest endpoint shift was 0.00181. The unadjusted 95% upper endpoint at LIAR2 $n = 300$ changed from +0.0000686 to −0.0001893. Exact endpoint comparisons and the script are in S1 File.

## LIAR2 partition counts

The cleaned LIAR2 partitions contain 18,336 training, 2,295 validation and 2,295 test records, compared with 18,369, 2,297 and 2,296 in the official partitions. Duplicate and label-conflict control excludes 33 training, two validation and one test records.

# S3 Text 日本語要旨

## 政治的テキストの真偽分類における量子カーネルの評価：入力表現とモデル調整条件の統制

土屋貴裕　京都外国語大学

本研究は、政治的テキストの真偽分類における量子カーネルの予測改善幅を推定し、入力表現とモデル選択条件が古典モデルとの比較に与える影響を検討した。

重複とラベル矛盾を除いたPolitiFactのニュース見出し981件とLIAR2の発言22,926件を対象に、各データセットで3段階の学習件数と10通りの乱数シードを用いた。全次元の入力を用いる古典モデルと量子モデルと同一の入力を用いる古典モデルを比較し、検証データでモデルを選択した。対応のあるテスト予測に基づいて推定の不確実性を評価した。

分析の結果、量子モデルと検証データで選択した古典モデルのmacro-F1差は−0.0309～＋0.0008であり、多重比較を調整した6区間すべてが0を含んだ。LIAR2では観測単位と話者単位のいずれで再標本化しても、量子モデルの改善幅の調整済み区間上限は全学習件数で0.015を下回った。PolitiFactの学習件数400では、量子モデルのmacro-F1が0.8206、当初の同一入力の古典カーネルが0.8200、全次元の古典モデルが0.8569であった。古典カーネルの調整条件を変更すると同一入力での性能差は＋0.0006から＋0.0157に変化したが、調整前後の直接差の区間は0を含んだ。

量子・古典モデルの性能差を適切に解釈するには、全次元と同一入力の古典モデルを比較対象に含め、それぞれのモデル調整条件を明示することが重要である。